\documentclass[11pt,a4paper]{article}
\usepackage{jheppub}
\makeatletter
\def\@fpheader{}
\makeatother
\usepackage[T1]{fontenc}
\usepackage{amsmath,amssymb,microtype}
\usepackage{bm,booktabs,multirow,placeins}
\graphicspath{{figures/}}
\newcommand{\Lam}{\Lambda_{\mathrm{eff}}}
\newcommand{\km}{\kappa_-}
\newcommand{\dd}{\mathrm{d}}
\newcommand{\ii}{\mathrm{i}}

\newcommand{\dS}{\mathrm{dS}}
\newcommand{\F}{\,{}_2F_1}
\newcommand{\SpectrumWidth}{.90\textwidth}

\title{Scalar quasinormal modes and strong cosmic censorship in modified Chaplygin-like dark-fluid black holes}
\author{Zeng-Yi Zhang,}
\author[1]{Hao-Peng Yan,\note{Corresponding author.}}
\author{Xiang-Qian Li}
\author{and Xiao-Jun Yue}
\affiliation{College of Physics and Optoelectronic Engineering,
Taiyuan University of Technology, Taiyuan 030024, China}
\emailAdd{yanhaopeng@tyut.edu.cn}

\abstract{We study quasinormal modes of a massless test scalar and strong
cosmic censorship in electrically neutral black holes immersed in
a modified Chaplygin-like dark fluid. We construct two black holes
with identical Cauchy and event horizon radii and identical
inner-horizon blueshift rates in de Sitter units. Both satisfy the
dominant energy condition, yet their photon-sphere modes decay at
different rates. The estimated ratios of decay to blueshift consequently
lie on opposite sides of the finite-energy threshold at the Cauchy
horizon. We derive the cold and Nariai boundaries of the three-horizon
region. When the fluid pressure contains a positive term linear in
the density, the cold merger radius and fluid intensity remain finite
and nonzero as the effective cosmological constant tends to zero.
We show that increasing either the linear coefficient or the exponent
of the inverse-power term strengthens the blueshift at fixed
black-hole horizon radii. By varying these parameters in opposite
directions, we can keep the blueshift unchanged while altering the
geometry near the photon sphere.}


\begin{document}
\maketitle
\flushbottom

\section{Introduction}
\label{sec:intro}

The presence of a Cauchy horizon poses a problem for predictability
in general relativity: the initial data do not uniquely determine
an extension beyond it. Strong cosmic censorship (SCC) proposes that
for generic initial data no extension of the maximal globally
hyperbolic development with the required regularity exists
\cite{Penrose1969,Dias2018}. Radiation reaching a Cauchy horizon is
blueshifted, an effect that can produce mass inflation in charged
black holes \cite{PoissonIsrael1990,Dafermos2003,Dafermos2005}.
In a de Sitter exterior, radiation along the event horizon
can decay exponentially at late times \cite{Brady1997}. The regularity
of the field at the inner horizon then depends on whether this decay
can offset the blueshift \cite{CostaFranzen2017,HintzVasy2017}.

For a massless test scalar, the ratio of the quasinormal-mode (QNM)
spectral gap \(\alpha\) to the Cauchy-horizon surface gravity \(\km\)
provides a way to quantify this competition. The numerator gives the
slowest decay rate, apart from the static constant solution. The
denominator sets the rate at which transverse derivatives are
amplified near the Cauchy horizon. If the ratio exceeds \(1/2\), the
scalar diagnostic for smooth initial data indicates local finite
energy and hence potential violation of the Christodoulou formulation
of SCC at the linear level \cite{HintzVasy2017,Cardoso2018,Dias2018}.
For Reissner--Nordstr\"om--de Sitter (RN-dS) black holes, Cardoso \emph{et al.} found that
the slowest decay can be set by photon-sphere (PS), de Sitter (dS), or
near-extremal (NE) modes, depending on the background \cite{Cardoso2018}.

The two rates in the scalar SCC criterion probe different regions
of the spacetime. The decay rate depends on wave propagation
outside the event horizon, whereas the blueshift rate is set by
the local geometry of the Cauchy horizon. In the RN-dS family,
however, fixing the Cauchy and event horizon radii in de Sitter
units uniquely determines the mass and the magnitude of the charge
in the same units. For a given test field, this fixes both rates.
To vary the decay rate while keeping the two radii and the
blueshift fixed, we need a family of solutions with more freedom
in the exterior geometry.

More generally, the late-time decay depends on both the
perturbing field and the geometry in which it propagates.
Changing the field can change the dominant mode, as illustrated
by charged scalars and fermions
\cite{CardosoStillSubtle2018,DiasCharged2019,Mo2018,Ge2019,Destounis2019,
LiWangJing2026}. Nonminimal couplings also modify the scalar spectrum
\cite{Guo2019,SangJiang2022,JiangTan2023}. Even for a fixed
scalar field, rotation \cite{DiasKdS2018,Davey2024} and
changes in the background geometry
\cite{LiuHigherD2019,Gan2019,LiuGuo2026,Shao2024,Lin2025}
can modify the least damped frequencies and hence the SCC
diagnostic \cite{KonoplyaZhidenko2022,Courty2023,Chrysostomou2025}.
Courty \emph{et al.}~\cite{Courty2023} found that the localized
perturbations of the RN-dS scalar potential they considered did
not remove the potential violation of SCC.
The regularity of the initial data also matters
\cite{DafermosShlapentokh2018}. Beyond the linear scalar problem,
nonlinear evolution
\cite{LukOh2019,CostaEtAl2017,Luna2019,LunaAddendum2021,
Rossetti2025,KehleVanDeMoortel2024} and quantum effects
\cite{HollandsWaldZahn2020} can affect the fate of the inner horizon.

The scalar SCC criterion has also been studied in accelerating
spacetimes \cite{ZhangJiang2023} and in de Sitter black holes
surrounded by dark matter \cite{Jiang2024}. A particularly
interesting example is an electrically neutral black hole
immersed in a Chaplygin-like dark fluid (CDF) \cite{Li2024}. Its density tends to
a constant at large radius, which gives a de Sitter exterior, while
the radially dependent part can support a Cauchy horizon without
electric charge. Related fluid solutions have also been studied in
the anti-de Sitter setting \cite{Li2023}. In the de Sitter case,
Fontana and de Oliveira examined the horizon multiplicity and
causal structure \cite{Fontana2026}, while B\'ecar \emph{et al.}
identified the PS, dS, and NE families in the scalar spectrum
\cite{Becar2024}. For a massless test scalar, the CDF analysis
of Ref.~\cite{YanCDF2026} found a narrow interval of fluid
intensities with potential SCC violation near the cold limit,
where the inner and event horizons merge. The threshold changes
from dS to PS control as the effective cosmological constant
increases.

The modified Chaplygin-like dark fluid (MCDF) provides a family
of solutions in which the radial density profile can be varied
in two ways. Its mean pressure \(p=A\rho-B/\rho^b\)
\cite{Zare2024} reproduces the CDF law at \(A=0,\ b=1\), while
\(A=1/3,\ b=0\) gives precisely the RN-dS geometry.
The coefficient \(A\) sets the central density power law, whereas
\(b\) can change the approach to the asymptotic density without
altering this power. Changing the equation of state thus modifies
the exterior wave potential through the Einstein equations.
This freedom allows us to compare black holes with the same
Cauchy and event horizon radii in de Sitter units, first allowing
the blueshift to vary and then matching it as well.

We find a qualitative change in the cold branch. For \(A>0\)
the merger radius and the fluid intensity remain nonzero as
the effective cosmological constant tends to zero, whereas
in the CDF case the merger occurs at progressively smaller
radii and intensities, both tending to zero. At positive curvature we find the same
competition between dS and PS modes at the threshold, with a
nonzero NE mode taking over sufficiently close to the cold
limit in the examples studied. At fixed horizon radii in de Sitter units,
increasing either \(A\) or \(b\) separately strengthens the
blueshift. When the changes in \(A\) and \(b\) compensate at
the Cauchy horizon, the PS damping can still change enough
to move the estimated gap ratio across \(1/2\).

Section~\ref{sec:geometry} presents the MCDF solution and its
horizon structure. Section~\ref{sec:scalar} formulates the
scalar wave problem and derives the finite-energy criterion at
the Cauchy horizon. Section~\ref{sec:numerics} describes the
numerical methods and presents the QNM spectra and SCC critical
curves. Section~\ref{sec:discussion} compares black holes with
matched horizon radii and examines how far apart the horizons
can be at the scalar threshold. Section~\ref{sec:conclusions}
summarizes our conclusions.

Throughout this paper we use units in which \(8\pi G=c=1\).
We quote numerical results in units of \(M\) unless otherwise indicated.

\section{Black holes immersed in a modified Chaplygin-like dark fluid}
\label{sec:geometry}

\subsection{Equation of state and black-hole solution}

We consider the static, spherically symmetric metric
\begin{equation}
 \dd s^2=-f(r)\dd t^2+\frac{\dd r^2}{f(r)}+r^2\dd\Omega_2^2,
 \label{eq:metric}
\end{equation}
where \(r\) is the areal radius and \(\dd\Omega_2^2\) is the unit-sphere metric.
We model the fluid by an effective anisotropic stress tensor
\(T^\mu{}_\nu=\mathrm{diag}(-\rho,p_r,p_t,p_t)\). Spherical symmetry requires equal
pressures in the two angular directions, but allows the radial
pressure to differ \cite{Li2024,Becar2024}. The mean pressure \(p=(p_r+2p_t)/3\) satisfies
\begin{equation}
 p=A\rho-B\rho^{-b},\qquad A\geq0,\quad B>0,\quad 0\leq b\leq1 .
 \label{eq:eos}
\end{equation}
For the metric \eqref{eq:metric}, the radial Einstein equations give
\(p_r=-\rho\), so \(p_t=(\rho+3p)/2\).
Radial stress conservation,
\begin{equation}
 p_r'+\frac{f'}{2f}(\rho+p_r)+\frac{2}{r}(p_r-p_t)=0,
\end{equation}
therefore reduces to
\begin{equation}
 \rho'=-\frac{3}{r}\big[(1+A)\rho-B\rho^{-b}\big].
 \label{eq:rhoprime}
\end{equation}
A prime denotes differentiation with respect to \(r\). Integrating
the equation for \(\rho^{1+b}\) gives
\begin{equation}
 \rho(r)=\left[\frac{B+(q/r^3)^{(1+A)(1+b)}}{1+A}\right]^{1/(1+b)},
 \label{eq:density}
\end{equation}
where the nonnegative integration parameter \(q\) controls the
radially varying contribution. The remaining radial equation is
\begin{equation}
 (rf)'=1-r^2\rho .
 \label{eq:einstein}
\end{equation}
For \((1+A)(1+b)>1\), its solution is \cite{Zare2024}
\begin{equation}
 \begin{aligned}
 f(r)&=1-\frac{2M}{r}-\frac{\Lam r^2}{3}
            \F[a_1,a_2;a_3;z(r)],\\
 \Lam&=\left(\frac{B}{1+A}\right)^{1/(1+b)},
 \end{aligned}
 \label{eq:lapse}
\end{equation}
with the Gauss hypergeometric parameters
\begin{equation}
 \begin{gathered}
 a_1=-\frac{1}{1+b},\quad a_2=\frac{a_1}{1+A},\quad a_3=1+a_2,\\
 z(r)=-\frac{1}{B}\left(\frac{q}{r^3}\right)^{(1+A)(1+b)} .
 \end{gathered}
 \label{eq:hyper}
\end{equation}
The special case \(A=b=0\) introduces a logarithmic term in
the metric function and is excluded from our scans.

At large radii the density approaches \(\Lam\), and the lapse
has the Schwarzschild--de Sitter asymptotics
\begin{equation}
 f(r)=1-\frac{2M}{r}-\frac{\Lam r^2}{3}+o(r^{-1}).
 \label{eq:far}
\end{equation}
The de Sitter radius is \(L_{\dS}=\sqrt{3/\Lam}\), so that
\(M^2\Lam\) measures the asymptotic curvature in mass units.
Setting \(q=0\) gives the exact Schwarzschild--de Sitter
metric. For \(A=0\) and \(b=1\), Eq.~\eqref{eq:lapse} reduces
to the CDF solution with \(\Lam=\sqrt{B}\) \cite{YanCDF2026}.
At fixed positive \(\Lam\), the equal hypergeometric parameters
at \(A=0,\ b>0\) give a finite solution for \(r>0\).
For the CDF comparisons we use its elementary form,
\(\F[a_1,a_1;1+a_1;z]=\sqrt{1-z}-\sqrt{-z}\,\mathrm{arsinh}\sqrt{-z}\).
We specify the asymptotic scale and the equation of state
independently by fixing \(\Lam\), \(A\), and \(b\) and setting
\(B=(1+A)\Lam^{1+b}\). We measure the fluid intensity \(q\)
in units of \(M^{3-2/(1+A)}\).

Near the center the radially varying term in Eq.~\eqref{eq:density}
dominates for any positive intensity. In this regime
\begin{equation}
 \rho(r)\sim D r^{-3(1+A)},\qquad
 D=\frac{q^{1+A}}{(1+A)^{1/(1+b)}} .
 \label{eq:central}
\end{equation}
Substitution into Eq.~\eqref{eq:einstein} gives
\((rf)'\sim-D r^{-1-3A}\). For \(A>0\), integration yields
\begin{equation}
 f(r)\sim\frac{D}{3A\,r^{1+3A}} .
 \label{eq:inner}
\end{equation}
For \(A=0\), the corresponding leading term of \(rf\) is
\(-D\ln r\) up to the choice of length in the logarithm.

For \(b=0\) and \(A>0\), the density is exactly
\(\Lam+D r^{-3(1+A)}\), so that
\begin{equation}
 f(r)=1-\frac{2M}{r}-\frac{\Lam r^2}{3}
       +\frac{D}{3A\,r^{1+3A}} .
 \label{eq:rn}
\end{equation}
The factor \(1/A\) reflects the logarithmic mass contribution
at \(A=b=0\). At \(A=1/3\), Eq.~\eqref{eq:rn} gives the Reissner--Nordstr\"om--de Sitter
(RN-dS) lapse, with the charge parameter given by
\begin{equation}
 Q^2=D=\frac{3}{4}q^{4/3}.
 \label{eq:charge}
\end{equation}
The MCDF source carries no electric charge, but the geometry
and the wave equation for a neutral test scalar coincide with
those of RN-dS. At fixed \(\Lam\), the RN-dS conditions
\(r_\pm^2 f(r_\pm)=0\) are two linear equations for \(M\)
and \(Q^2\). They determine both uniquely when \(r_+\ne r_-\).
In the MCDF family we can instead vary \(A\) or \(b\) and
adjust \(M\) and \(q\) to preserve the two horizon locations.

The local slope of the density profile relates the energy
conditions to the horizon geometry. Define
\begin{equation}
 \gamma_\rho(r)=-\frac{\dd\ln\rho}{\dd\ln r}
 =3(1+A)\left[1-\left(\frac{\Lam}{\rho}\right)^{1+b}\right].
 \label{eq:slope}
\end{equation}
By stress conservation, \(p_t/\rho=\gamma_\rho/2-1\).
For \(q>0\) the slope decreases from \(3(1+A)\) to zero.
The radial null energy condition is saturated, and the tangential null
and weak energy conditions hold. The strong energy condition
requires \(\gamma_\rho\ge 2\), whereas the dominant energy condition
(DEC) requires \(\gamma_\rho\le 4\). Hence the DEC holds at all radii
for \(A\le 1/3\). For larger \(A\), the region where
\(p_t>\rho\) can extend beyond the event horizon.

We use \(A>1/3\) as a phenomenological extension to steeper
profiles. Since \(\gamma_\rho\) decreases outwards, the DEC holds
everywhere from the Cauchy horizon outwards if and only if
\(\gamma_\rho(r_-)\le4\). The derivative \(\dd p/\dd\rho\) of the
mean pressure can exceed unity. Identifying it with a squared propagation
speed would require a dynamical model of the anisotropic stresses,
which the background equation of state does not supply.
We use the equation of state to vary the static density profile
and study the response of a test scalar on each background.

\subsection{Horizon structure and the three-horizon domain}

\begin{figure}[!htbp]
 \centering
 \includegraphics[width=\textwidth]{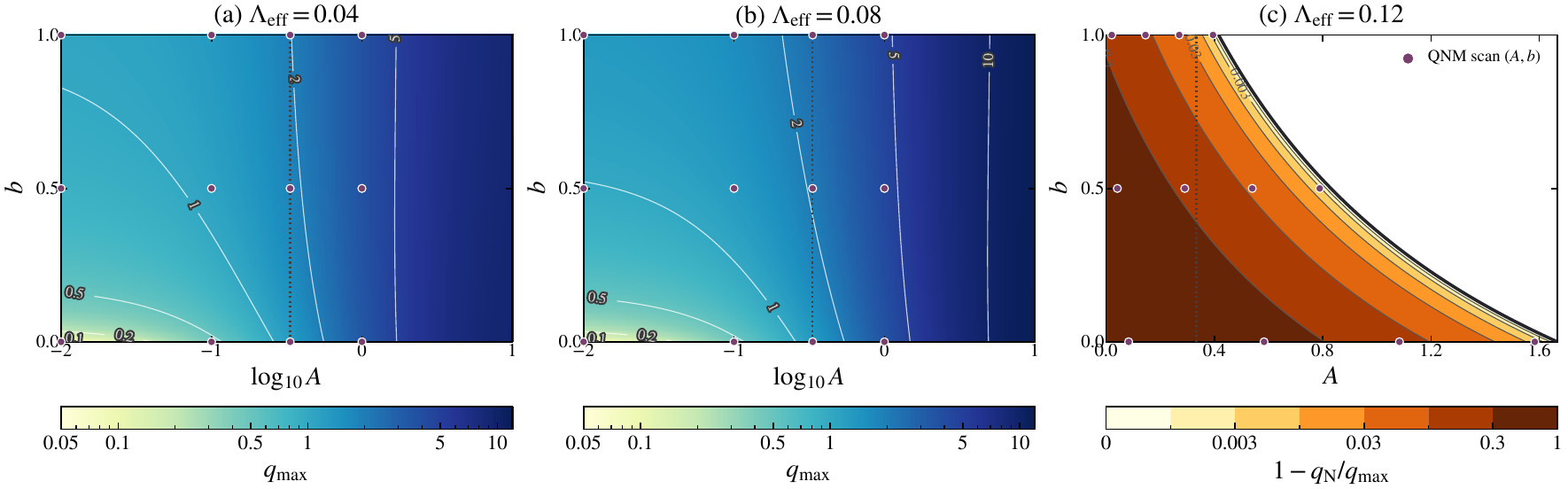}
 \caption{Three-horizon domains \(q_{\rm N}<q<q_{\max}\) at three
 values of \(M^2\Lam\), with \(q_{\rm N}\) and \(q_{\max}\) the
 lower and upper intensity bounds. In (a) and (b), \(q_{\rm N}=0\);
 the white curves are common contours of \(q_{\max}\). Panel (c)
 shows the fractional intensity range \(1-q_{\rm N}/q_{\max}\).
 The black curve is the triple-horizon boundary \(A_{\max}(b)\);
 the gray lines are contours of the interval width. Vertical dotted lines indicate \(A=1/3\). Purple dots
 mark the parameter choices used in Figs.~\ref{fig:low}--\ref{fig:high}.}
 \label{fig:domains}
\end{figure}
\begin{figure}[!htbp]
 \centering
 \includegraphics[width=.82\textwidth]{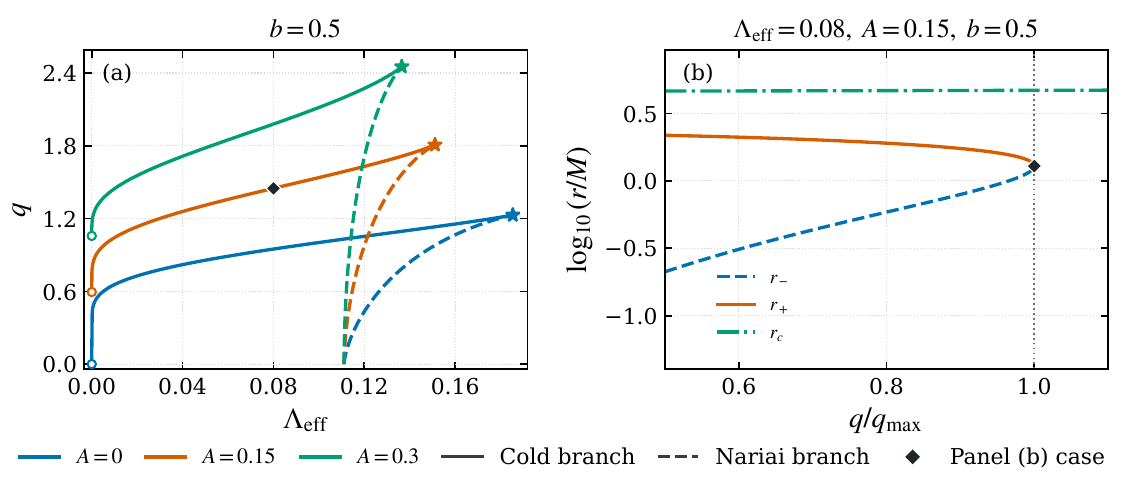}
 \caption{(a) Cold (solid) and Nariai (dashed) branches at \(b=0.5\).
 Stars mark triple horizons. Open circles are cold endpoints
 as \(\Lam\to0^+\); they occur at nonzero \(q\) for \(A>0\).
 (b) Horizon radii at \((M^2\Lam,A,b)=(0.08,0.15,0.5)\).
 The diamond in (a) identifies the same cold configuration as
 the diamond at \(q/q_{\max}=1\) in (b), where \(r_-=r_+\).}
 \label{fig:horizons}
\end{figure}

The lapse has at most three distinct positive roots. Since
\(r>0\), these are also the roots of \(rf(r)\), whose derivative
is particularly simple by Eq.~\eqref{eq:einstein}. For \(q>0\),
Eq.~\eqref{eq:slope} gives
\begin{equation}
 \frac{(r^2\rho)'}{r\rho}=2-\gamma_\rho .
\end{equation}
As \(\rho\) decreases outward, the right-hand side
increases from \(-(1+3A)\) to \(2\). Thus \(r^2\rho\) has a
single minimum and \((rf)'\) has at most two positive zeros.
By Rolle's theorem, \(f\) has at most three positive roots.
Since \(rf\) is positive near the center and negative at large
radius, three simple roots exist precisely when the local
minimum of \(rf\) is negative and its local maximum is positive.
At \(q=0\) the Schwarzschild--de Sitter lapse has at most two
positive roots. This counting argument extends the CDF horizon
analysis of Ref.~\cite{Fontana2026} to the equation of state
\eqref{eq:eos}.

In the three-horizon region, the roots \(r_-<r_+<r_c\) are the
Cauchy, event, and cosmological horizons, respectively. The wave
problem is posed in the static exterior \(r_+<r<r_c\), whereas
the regularity test is applied at \(r_-\). For all backgrounds
we normalize the Killing time as in Eq.~\eqref{eq:metric} and
use it for both QNM frequencies and surface gravities,
\begin{equation}
 \kappa_i=\frac{|f'(r_i)|}{2},\qquad i=-,+,c .
 \label{eq:gravities}
\end{equation}

For fixed \((M,\Lam,A,b)\), denote the lower and upper bounds of
the three-horizon interval by \(q_{\rm N}\) and \(q_{\max}\),
respectively. Its upper bound is the cold limit \(r_-=r_+\).
When the lower bound is positive it is the Nariai limit
\(r_+=r_c\); when the three-horizon interval extends to
arbitrarily small positive \(q\), we set \(q_{\rm N}=0\).
Figure~\ref{fig:domains} maps this interval.

For a double root \(r_d\), \(f(r_d)=f'(r_d)=0\) implies
\(\rho(r_d)=r_d^{-2}\) by Eq.~\eqref{eq:einstein}.
Set \(u=q^{1+A}/r_d^{1+3A}\). At fixed \(A,b\), the density
condition and \(f(r_d)=0\) give the boundary curve
\begin{equation}
 \begin{aligned}
 r_d(u)&=\frac{6M}{3-H(u)},\\
 q_d(u)&=[u\,r_d(u)^{1+3A}]^{1/(1+A)},\\
 B_d(u)&=\frac{1+A-u^{1+b}}{r_d(u)^{2(1+b)}} ,
 \end{aligned}
 \label{eq:boundary}
\end{equation}
where the hypergeometric contribution to the lapse at the
degenerate horizon is given by
\begin{equation}
 \begin{split}
 H(u)={}&\left(1-\frac{u^{1+b}}{1+A}\right)^{1/(1+b)}\\
 &\quad\times\F\left[a_1,a_2;a_3;
       -\frac{u^{1+b}}{1+A-u^{1+b}}\right].
 \end{split}
\end{equation}
Here \(0\le u<(1+A)^{1/(1+b)}\) and the physical radius is
positive. In particular, inserting \(B_d\) into the lapse gives
\(3f(r_d)=3-6M/r_d-H(u)\), which fixes \(r_d\).

Differentiating Eq.~\eqref{eq:einstein} at a double root gives
\begin{equation}
 f''(r_d)=\frac{\gamma_\rho(r_d)-2}{r_d^2}
         =\frac{3u^{1+b}-2}{r_d^2}.
 \label{eq:double}
\end{equation}
A positive second derivative corresponds to a minimum of the
lapse, where the Cauchy and event horizons merge (cold limit).
A negative second derivative corresponds to a maximum, where
the event and cosmological horizons merge (Nariai limit)
\cite{Romans1992,CastroMarianiToldo2023}. At the junction of
the two branches the second derivative vanishes, while the
third derivative remains nonzero:
\begin{equation}
 u_{\rm tr}=(2/3)^{1/(1+b)},\quad
 f'''(r_{\rm tr})=-\frac{2(1+b)(1+3A)}{r_{\rm tr}^3}.
 \label{eq:triple}
\end{equation}
The three horizons therefore coincide at a triple root.
At this radius the strong energy condition is saturated,
with \(p_t(r_{\rm tr})=0\). We
denote the corresponding value of \(\Lam\) by
\(\Lambda_{\rm tr}\).

To see when a positive lower bound is required, consider
the Schwarzschild--de Sitter solution at \(q=0\). Its event
and cosmological horizons coincide at \(r=3M\) when
\(M^2\Lam=1/9\). Below this value the event and cosmological
horizons are already separated at \(q=0\), although there is
no Cauchy horizon there. The three-horizon interval can then
extend to arbitrarily small positive intensity, so \(q_{\rm N}=0\)
(also the lower bound at equality). Above \(1/9\), the \(q=0\)
lapse has no static exterior. If a three-horizon interval
exists there, it opens at a positive Nariai intensity.
Figure~\ref{fig:domains} shows how the allowed intensity interval
depends on the equation of state. At \(M^2\Lam=0.12\) it closes
at a finite \(A_{\max}(b)\).

As \(\Lam\to0^+\), the endpoint of the cold branch depends on
whether \(A\) vanishes, as illustrated in Fig.~\ref{fig:horizons}(a).
For \(A>0\) the excess mass integral converges at infinity
even when \(B=0\). Taking \(B\to0^+\) in Eq.~\eqref{eq:lapse} gives
\begin{equation}
 f_0(r)=1-\frac{2M}{r}+\frac{D}{3A\,r^{1+3A}} .
 \label{eq:limiting}
\end{equation}
The double-root conditions for this limiting lapse yield
\begin{equation}
 \begin{split}
 r_{d,0}&=\frac{6AM}{1+3A},\\
 q_{d,0}&=\left[(1+A)^{1/(1+b)}r_{d,0}^{1+3A}\right]^{1/(1+A)}.
 \end{split}
\end{equation}
For \(A=0\) and \(b>0\), the two equal hypergeometric parameters
instead give a logarithmic term as \(u\to1^-\):
\(H(u)=\ln(1-u^{1+b})/(1+b)+O(1)\)
\cite[Sec.~15.8(ii)]{Olver2010}. Thus \(H(u)\to-\infty\), so
Eq.~\eqref{eq:boundary} gives \(r_d\to0\) and \(q_d=u r_d\to0\).
In either case the cosmological
horizon recedes to infinity. Fig.~\ref{fig:horizons}\,(b) follows the three
horizons across one cold boundary and shows that only the
cosmological root remains above \(q_{\max}\).

The motion of the horizons in Fig.~\ref{fig:horizons}\,(b) follows directly
from the density profile. At fixed \(M,\Lam,A,b\), differentiating
Eq.~\eqref{eq:einstein} and using Eq.~\eqref{eq:far} gives
\begin{equation}
 r\,\partial_q f(r)=\int_r^\infty R^2\,\partial_q\rho(R)\,\dd R>0
 \qquad(q>0).
 \label{eq:fq}
\end{equation}
Each simple horizon moves according to
\(\dd r_i/\dd q=-\partial_q f(r_i)/f'(r_i)\).
Since \(f'(r_-)<0<f'(r_+)\), increasing \(q\) moves the inner
horizon outwards and the event horizon inwards. Thus
\begin{equation}
 s_h=1-\frac{r_-}{r_+}
 \label{eq:gap}
\end{equation}
decreases strictly to zero at the cold boundary. This ratio
measures a separation in areal radii, independently of the
normalization of \(q\).

The exterior geometry also determines the unstable circular
null orbit. Its radius \(r_{\rm ph}\) is the unique maximum of
the optical potential \(P(r)=f(r)/r^2\) in the static region.
Indeed, Eqs.~\eqref{eq:rhoprime} and \eqref{eq:einstein} give
\begin{equation}
 \begin{aligned}
 (r^4 P')'&=r^2\rho\gamma_\rho-2,\\
 \frac{\dd\ln(r^2\rho\gamma_\rho)}{\dd\ln r}
 &=2-3(1+A)(1+b)+b\gamma_\rho<0 .
 \end{aligned}
 \label{eq:optical}
\end{equation}
The last expression is at most \(-1-3A\) by Eq.~\eqref{eq:slope}.
Thus \(r^4P'\) is strictly concave. It is positive at \(r_+\)
and negative at \(r_c\), so it crosses zero only once, with
negative slope.

\section{Massless scalar perturbations and the SCC criterion}
\label{sec:scalar}

We consider a massless, minimally coupled scalar field on a fixed
MCDF black-hole background. We first determine how rapidly scalar
perturbations decay in the exterior. We then examine whether this
decay is sufficient to offset the blueshift at the Cauchy horizon.
The finite-energy condition requires the field and its first
derivatives to be locally square integrable across the horizon,
i.e., \(\Phi\in H^1_{\rm loc}\)
\cite{HintzVasy2017,Cardoso2018,Dias2018}.

We separate the massless wave equation \(\Box\Phi=0\) using
\begin{equation}
 \Phi(t,r,\theta,\phi)=e^{-\ii\omega t}Y_{\ell m}(\theta,\phi)
 \frac{\psi(r)}{r}.
 \label{eq:separation}
\end{equation}
With \(\dd r_*/\dd r=f^{-1}\) defining the tortoise coordinate,
the radial equation becomes
\begin{equation}
 \frac{\dd^2\psi}{\dd r_*^2}+[\omega^2-V_\ell(r)]\psi=0 ,
 \label{eq:radial}
\end{equation}
\begin{equation}
 V_\ell(r)=f(r)\left[\frac{\ell(\ell+1)}{r^2}+\frac{f'}{r}\right].
 \label{eq:potential}
\end{equation}
QNMs are ingoing at the event horizon and outgoing at the
cosmological horizon:
\begin{equation}
 \psi\sim e^{-\ii\omega r_*}\quad(r\to r_+),\qquad
 \psi\sim e^{+\ii\omega r_*}\quad(r\to r_c).
 \label{eq:bc}
\end{equation}
With our time convention \(\operatorname{Im}\omega>0\)
would imply growth. Such a solution would decay at both
tortoise endpoints by Eq.~\eqref{eq:bc}. Defining
\(\mathcal{D}=\partial_{r_*}-f/r\), we can therefore integrate
the radial equation by parts without boundary terms:
\begin{equation}
 \begin{aligned}
 \omega^2\int |\psi|^2\dd r_* &=
 \int |\mathcal{D}\psi|^2\dd r_*\\
 &\quad +\int\frac{f\ell(\ell+1)}{r^2}|\psi|^2\dd r_* \geq 0 .
 \end{aligned}
 \label{eq:mode-stability}
\end{equation}
For a nontrivial mode this identity requires \(\omega^2\)
to be real and nonnegative, ruling out growing scalar QNMs
in the exterior.

To see how an exterior mode contributes at the future Cauchy
horizon, consider the inner-horizon expansion used in
Refs.~\cite{Cardoso2018,Dias2018,YanCDF2026}. On a
subextremal background,
\begin{equation}
 \begin{aligned}
 f(r)&=-2\km(r-r_-)+O((r-r_-)^2),\\
 r_*&=-\frac{\ln |r-r_-|}{2\km}+O(1).
 \end{aligned}
 \label{eq:inner-local}
\end{equation}
The bounded term absorbs the choice of reference length in
the logarithm. Since the potential vanishes at the inner horizon,
the two leading radial solutions are plane waves in \(r_*\).
To distinguish their regularity, introduce the null coordinates
\begin{equation}
 u=t-r_*,\qquad v=t+r_* .
 \label{eq:null}
\end{equation}
The outgoing chart \((u,r)\) is regular on the branch of the
future Cauchy horizon reached as \(v\to+\infty\). Restoring
the time dependence, the outgoing wave is proportional to
\(e^{-\ii\omega u}\) and is regular there. For the ingoing
wave, Eq.~\eqref{eq:inner-local} gives, at fixed \(u\),
\begin{equation}
 e^{-\ii\omega v}=e^{-\ii\omega u}e^{-2\ii\omega r_*}
       \ \propto\ e^{-\ii\omega u}|r-r_-|^{\ii\omega/\km}.
 \label{eq:transmitted}
\end{equation}
Let \(x=r-r_-\) between the Cauchy and event horizons.
For a decaying mode with nonzero transmission, differentiating
the leading term in Eq.~\eqref{eq:transmitted} with respect to
\(r\) at fixed \(u\) introduces a factor proportional to \(1/x\).
With volume element \(r^2\,\dd u\,\dd r\,\dd\Omega_2\),
this derivative is locally square integrable if and only if
\begin{equation}
 \int_0^\varepsilon x^{-2\operatorname{Im}\omega/\km-2}\,\dd x<\infty
 \quad\Longleftrightarrow\quad
 -\frac{\operatorname{Im}\omega}{\km}>\frac12 .
 \label{eq:H1}
\end{equation}
The factor \(1/2\) arises because the squared
derivative must be integrable.

To infer late-time regularity from exterior frequencies we
assume that generic smooth data excite the slowest decaying
radiative modes and that these modes govern the late-time
field derivatives \cite{HintzVasy2017,Dias2018}. Their propagation
into the interior must also produce a nonzero coefficient of
Eq.~\eqref{eq:transmitted}. We define
\begin{equation}
 \beta=\frac{\alpha}{\km},\qquad
 \alpha=\inf_{\operatorname{Im}\omega_{\ell n}<0}
                    [-\operatorname{Im}\omega_{\ell n}],
 \label{eq:beta}
\end{equation}
where the infimum runs over the decaying multipoles and
overtones. The static solution \(\psi\propto r\) at \(\ell=0\)
represents a constant field. Its derivatives vanish, whereas
the nonzero NE mode at the same multipole contributes to
the radiative spectrum.
Under these assumptions, \(\beta>1/2\) signals potential
violation of the Christodoulou formulation of SCC for a
linear test scalar on a fixed, subextremal MCDF background.
In Sec.~\ref{sec:numerics} we examine the transmission of
representative dS, PS, and NE modes to the Cauchy horizon.

\section{Numerical methods and results}
\label{sec:numerics}

\subsection{Numerical methods}

\noindent\textit{Pseudospectral method.}
We solve the radial equation by Chebyshev collocation
\cite{Jansen2017,YanCDF2026}. We map the interval between
the event and cosmological horizons to \(-1\leq\xi\leq1\) by
\begin{equation}
 g\bigl[r(\xi)\bigr]=\frac{1-\xi}{2}\,g(r_+)
                    +\frac{1+\xi}{2}\,g(r_c).
 \label{eq:radial-map}
\end{equation}
We use \(g(r)=1/r\) to resolve the region near the black hole
when the horizons are widely separated and \(g(r)=r\) for a
narrow exterior. We also use logarithmic and power-law maps
to resolve near-horizon structure and check convergence.

We factor out the horizon phases in Eq.~\eqref{eq:bc} by writing
\begin{equation}
 \psi=e^{\ii\omega h}y,\qquad h'=\frac{\sigma}{f},\qquad
 \sigma(r_+)=-1,\quad \sigma(r_c)=1 .
 \label{eq:phase-factor}
\end{equation}
These endpoint values of the radial phase function \(\sigma\)
ensure that \(h\) approaches \(-r_*\) and \(+r_*\) up to regular
terms at the respective horizons, and \(y\) is regular at both.
Using the unique maximum of \(P\), we choose
\begin{equation}
 \sigma(r)=\operatorname{sgn}(r-r_{\rm ph})
              \sqrt{1-\frac{P(r)}{P(r_{\rm ph})}} .
 \label{eq:height}
\end{equation}
The change of sign makes \(\sigma\) smooth at \(r_{\rm ph}\).
Since \((1-\sigma^2)/f=1/[P(r_{\rm ph})r^2]\), the transformed
equation is regular at the two horizons:
\begin{equation}
 \begin{split}
 0={}& f y''+(f'+2\ii\omega \sigma)y'\\
 &+\left[-\frac{V_\ell}{f}+\ii\omega \sigma'
       +\frac{\omega^2}{P(r_{\rm ph})r^2}\right]y .
 \end{split}
 \label{eq:regular-radial}
\end{equation}
We approximate \(y\) by a polynomial of degree \(N\) and impose
Eq.~\eqref{eq:regular-radial} at the Chebyshev--Lobatto nodes
\(\xi_j=\cos(j\pi/N)\), \(j=0,\ldots,N\), including the
endpoint limits. The nodal values \(\bm y\) satisfy
\begin{equation}
 (M_0+\omega M_1+\omega^2 M_2)\bm y=0 .
 \label{eq:cheb-qep}
\end{equation}
After linearization we match the complex frequencies at two
orders, typically \(N=54,68\). For the threshold checks we
require relative changes below \(10^{-4}\) in frequency and
\(3\times10^{-4}\) in damping, with an absolute tolerance floor
of \(10^{-9}\) in mass units.

\noindent\textit{Direct integration.}
We check selected frequencies by two-sided integration
\cite{KonoplyaZhidenko2011}. Starting with ingoing and outgoing
Frobenius solutions at \(r_+\) and \(r_c\), respectively, we
integrate to a common point in the static region. A QNM occurs
when the two solutions are linearly dependent. We locate the
zero of their Wronskian near the spectral estimate and vary
the starting distances from the horizons to test stability.

We also continue selected ingoing solutions from the event
horizon into the black hole \cite{Miguel2021}. Matching to the two
local solutions at the Cauchy horizon by their Wronskians
isolates the coefficient of the nonregular term in
Eq.~\eqref{eq:transmitted}. We verify the result by integrating
the radial equation directly from one black-hole horizon towards
the other.

\noindent\textit{WKB approximation.}
For the PS sector we also use the first-order barrier WKB
approximation \cite{SchutzWill1985,Konoplya2003,Konoplya2019},
\begin{equation}
 (\omega_{\ell n}^{\rm WKB})^2 \simeq V_\ell(r_0)
 -\ii\left(n+\tfrac12\right)
       \sqrt{-2\left.\frac{\dd^2V_\ell}{\dd r_*^2}\right|_{r_0}},
 \label{eq:wkb}
\end{equation}
where \(r_0\) is the maximum of the scalar potential.
In the eikonal limit the fundamental damping rate tends to
\(\lambda_L/2\), where \(\lambda_L\) is the coordinate-time
Lyapunov exponent of the photon orbit \cite{Cardoso2009}:
\begin{equation}
 \lambda_L^2=\frac{f(r_{\rm ph})}{2r_{\rm ph}^2}
                  [2f(r_{\rm ph})-r_{\rm ph}^2 f''(r_{\rm ph})].
 \label{eq:lyapunov}
\end{equation}

\begin{table}[!b]
 \centering
 \caption{Lowest resolved nonzero damping ratios
 \(\beta_\ell=-\operatorname{Im}\omega_\ell/\km\) on six backgrounds.
 Direct integration checks the same complex roots as the
 pseudospectral method. The first-order WKB values refer to
 the fundamental PS mode; dashes denote omitted comparisons.
 Only the displayed intensity ratios are rounded to three
 significant figures.}
 \label{tab:validation}
 \footnotesize
 \setlength{\tabcolsep}{2.8pt}
 \begin{tabular}{cccc l ccccc}
 \toprule
 \(A\)&\(b\)&\(M^2\Lam\)&\(q/q_{\max}\)&Method&
 \(\ell=0\)&\(\ell=1\)&\(\ell=2\)&\(\ell=10\)&\(\ell=20\)\\
 \midrule
 \multirow{3}{*}{$1/3$} & \multirow{3}{*}{$0$} & \multirow{3}{*}{$0.06$} & \multirow{3}{*}{$0.994$} & Pseudospectral & 0.853901 & 0.795833 & 0.775418 & 0.764924 & 0.764466 \\
 & & &  & Direct integration & 0.853901 & 0.795833 & 0.775418 & 0.764924 & 0.764466 \\
 & & &  & WKB & --- & --- & --- & 0.765061 & 0.764502 \\
\addlinespace[3pt]
\multirow{3}{*}{$1/3$} & \multirow{3}{*}{$0$} & \multirow{3}{*}{$0.08$} & \multirow{3}{*}{$0.980$} & Pseudospectral & 0.458664 & 0.355903 & 0.345827 & 0.340778 & 0.340559 \\
 & & &  & Direct integration & 0.458664 & 0.355903 & 0.345827 & 0.340778 & 0.340559 \\
 & & &  & WKB & --- & --- & --- & 0.340794 & 0.340564 \\
\addlinespace[3pt]
\multirow{3}{*}{$1/3$} & \multirow{3}{*}{$0.5$} & \multirow{3}{*}{$0.08$} & \multirow{3}{*}{$0.980$} & Pseudospectral & 0.779014 & 0.529233 & 0.514969 & 0.508523 & 0.508257 \\
 & & &  & Direct integration & 0.779014 & 0.529233 & 0.514969 & 0.508523 & 0.508257 \\
 & & &  & WKB & --- & --- & --- & 0.508582 & 0.508273 \\
\addlinespace[3pt]
\multirow{3}{*}{$1/3$} & \multirow{3}{*}{$0.5$} & \multirow{3}{*}{$0.12$} & \multirow{3}{*}{$0.980$} & Pseudospectral & 0.538596 & 0.316116 & 0.315280 & 0.314982 & 0.314971 \\
 & & &  & Direct integration & 0.538596 & 0.316116 & 0.315280 & 0.314982 & 0.314971 \\
 & & &  & WKB & --- & --- & --- & 0.314910 & 0.314952 \\
\addlinespace[3pt]
\multirow{3}{*}{$0$} & \multirow{3}{*}{$1$} & \multirow{3}{*}{$0.08$} & \multirow{3}{*}{$0.980$} & Pseudospectral & 0.623131 & 0.426542 & 0.413379 & 0.406480 & 0.406157 \\
 & & &  & Direct integration & 0.623131 & 0.426542 & 0.413379 & 0.406480 & 0.406157 \\
 & & &  & WKB & --- & --- & --- & 0.406432 & 0.406144 \\
\addlinespace[3pt]
\multirow{3}{*}{$1/3$} & \multirow{3}{*}{$1$} & \multirow{3}{*}{$0.08$} & \multirow{3}{*}{$0.980$} & Pseudospectral & 0.822509 & 0.639046 & 0.625170 & 0.620121 & 0.619963 \\
 & & &  & Direct integration & 0.822509 & 0.639046 & 0.625170 & 0.620121 & 0.619963 \\
 & & &  & WKB & --- & --- & --- & 0.620356 & 0.620027 \\
\bottomrule
 \end{tabular}
\end{table}

For each multipole let \(\beta_\ell\) be the smallest
\(-\operatorname{Im}\omega/\km\) among its resolved decaying roots.
We estimate the gap ratio with
\begin{equation}
 \beta_{\rm cand}
  =\min\left\{\min_{0\le\ell\le\ell_{\max}}\beta_\ell,
                      \frac{\lambda_L}{2\km}\right\}.
 \label{eq:envelope}
\end{equation}
We normally compute the spectrum through \(\ell=20\), including
oscillatory and purely damped roots at each multipole. Selected checks extend to
\(\ell=40\) and \(60\). We follow individual roots in the
complex plane, since ordering the frequencies by damping alone
can interchange two distinct branches. Since finite-\(\ell\)
damping rates can approach the eikonal limit from either side,
we use Eq.~\eqref{eq:envelope} as a numerical estimate of the
spectral gap ratio.

\subsection{Results}

Table~\ref{tab:validation} compares the methods on six backgrounds.
The first provides an RN-dS benchmark: we set the electric
charge ratio of the equivalent RN-dS black hole to
\(Q/Q_{\max}=0.996\) exactly. Equation~\eqref{eq:charge} then gives
\(q/q_{\max}=(Q/Q_{\max})^{3/2}\) for the fluid intensity.
For \(\ell=0,1,2,10\) the complex frequencies in units of \(\km\)
agree with Table~I of Ref.~\cite{Cardoso2018} to within \(10^{-9}\).
The two numerical methods agree to all six displayed decimals
on every background. WKB reproduces the large-\(\ell\) trend,
but the low multipoles must be resolved separately. For example,
in the fourth group the \(\ell=0\) ratio exceeds \(1/2\)
while the \(\ell=1\) ratio lies below it.

\begin{figure}[!htbp]
 \centering
 \includegraphics[width=\SpectrumWidth]{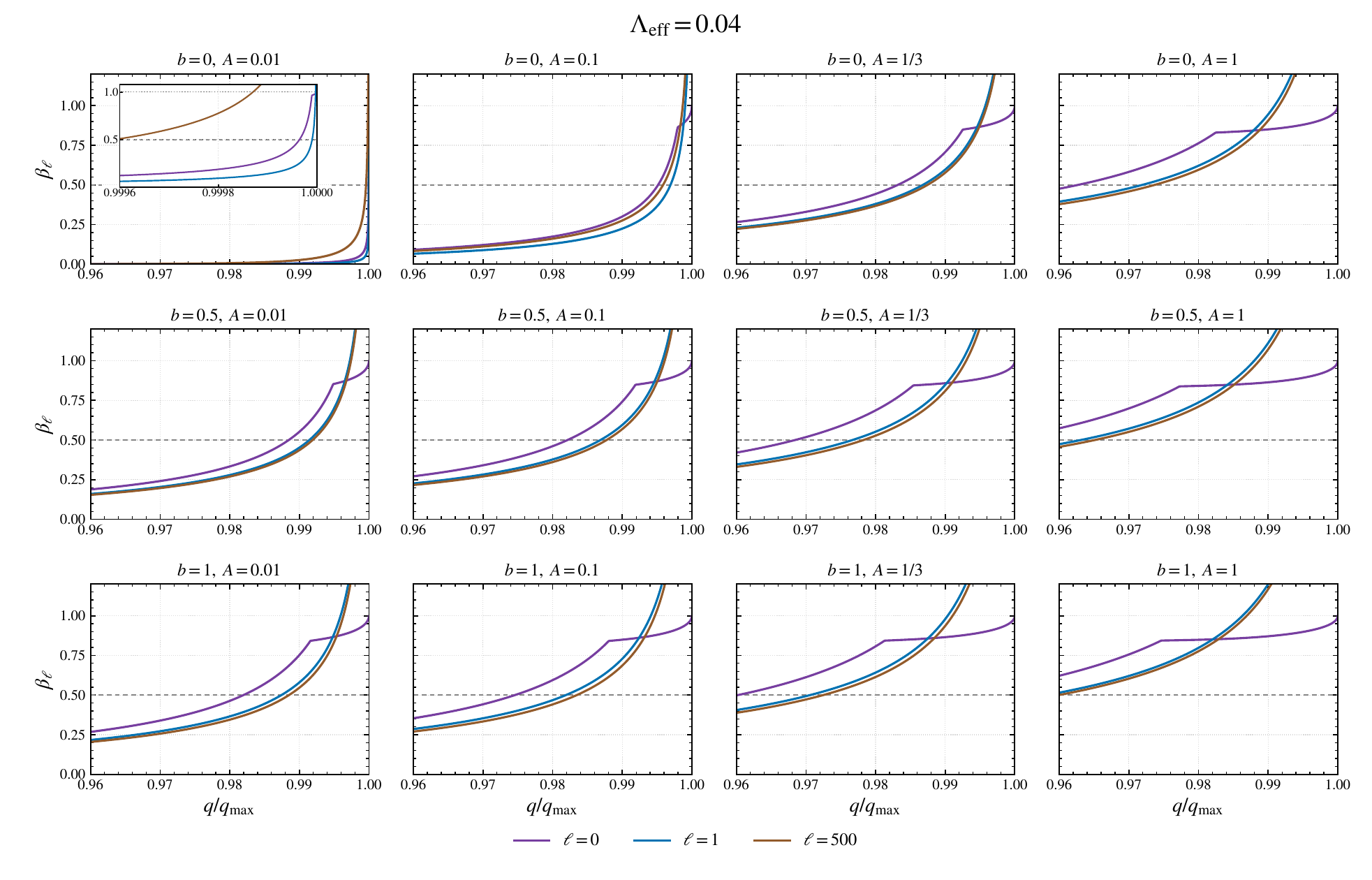}
 \caption{Scalar damping ratios at \(M^2\Lam=0.04\). Rows
 show \(b=0,0.5,1\); columns show \(A=0.01,0.1,1/3,1\).
 The first three columns satisfy the DEC at all radii.
  The curves show the least damped resolved modes at \(\ell=0,1\)
 and the first-order PS WKB estimate at \(\ell=500\).
 The horizontal reference is \(\beta=1/2\).
 The inset follows the nonzero \(\ell=0\) mode on the
 subextremal side and marks \(\beta=1\) with a dotted line.
 The diagnostic is not evaluated at \(q=q_{\max}\).}
 \label{fig:low}
\end{figure}

The three families identified in the CDF spectrum
\cite{Becar2024,YanCDF2026} also occur here. PS modes are
generally oscillatory and are associated with unstable null
trapping. We distinguish the two purely damped branches by
how their frequencies scale. The fundamental massless scalar
mode of empty de Sitter space has \(\omega=-\ii\ell/L_{\dS}\)
for \(\ell\geq1\) \cite{Cardoso2018}. At \(A=0.3,\ b=1\) and
\(q/q_{\max}=0.98\), we find that the damping of the purely
imaginary \(\ell=1\) root in de Sitter units approaches unity
as \(M^2\Lam\) decreases. By contrast, the damping of the
nonzero \(\ell=0\) NE mode tends to zero as the two black-hole
horizons coalesce, a behavior also found in other de Sitter
models \cite{Joykutty2022,Hintz2025}.

\begin{figure}[!htbp]
 \centering
 \includegraphics[width=\SpectrumWidth]{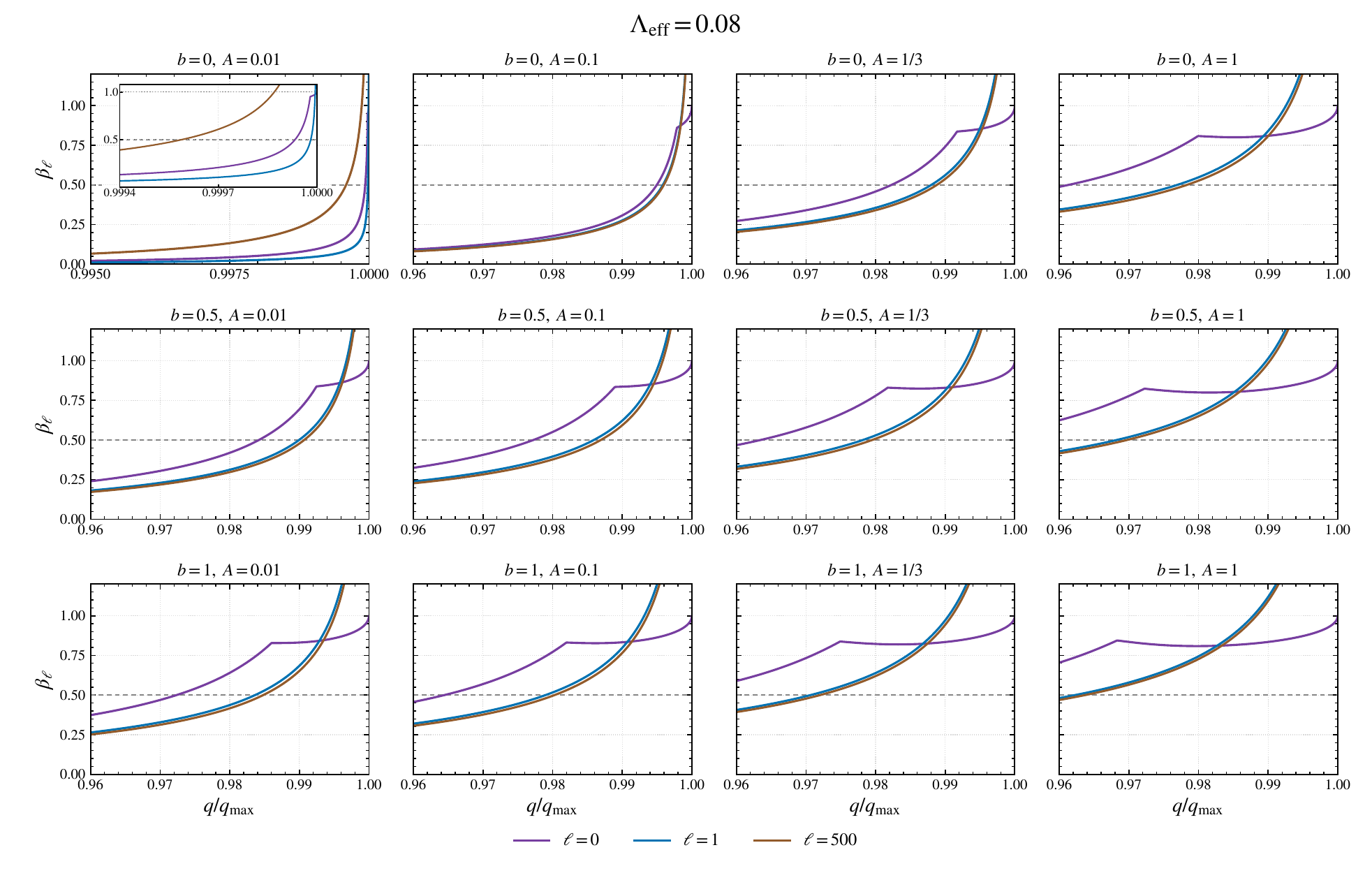}
 \caption{Scalar damping ratios at \(M^2\Lam=0.08\), with the
 same \(A,b\) grid and mode labels as in Fig.~\ref{fig:low}.
  The \(\ell=0,1\) curves show the least damped nonstatic
  mode resolved at each multipole; the \(\ell=500\) curve is the
 first-order PS WKB estimate. The dashed horizontal line
 gives the scalar threshold \(\beta=1/2\). The inset in
 the \(A=0.01,\ b=0\) panel resolves
 \(0.9994\leq q/q_{\max}<1\), where the nonzero
 \(\ell=0\) mode approaches the dotted \(\beta=1\)
 reference line from the subextremal side.}
 \label{fig:mid}
\end{figure}

\begin{figure}[!htbp]
 \centering
 \includegraphics[width=\SpectrumWidth]{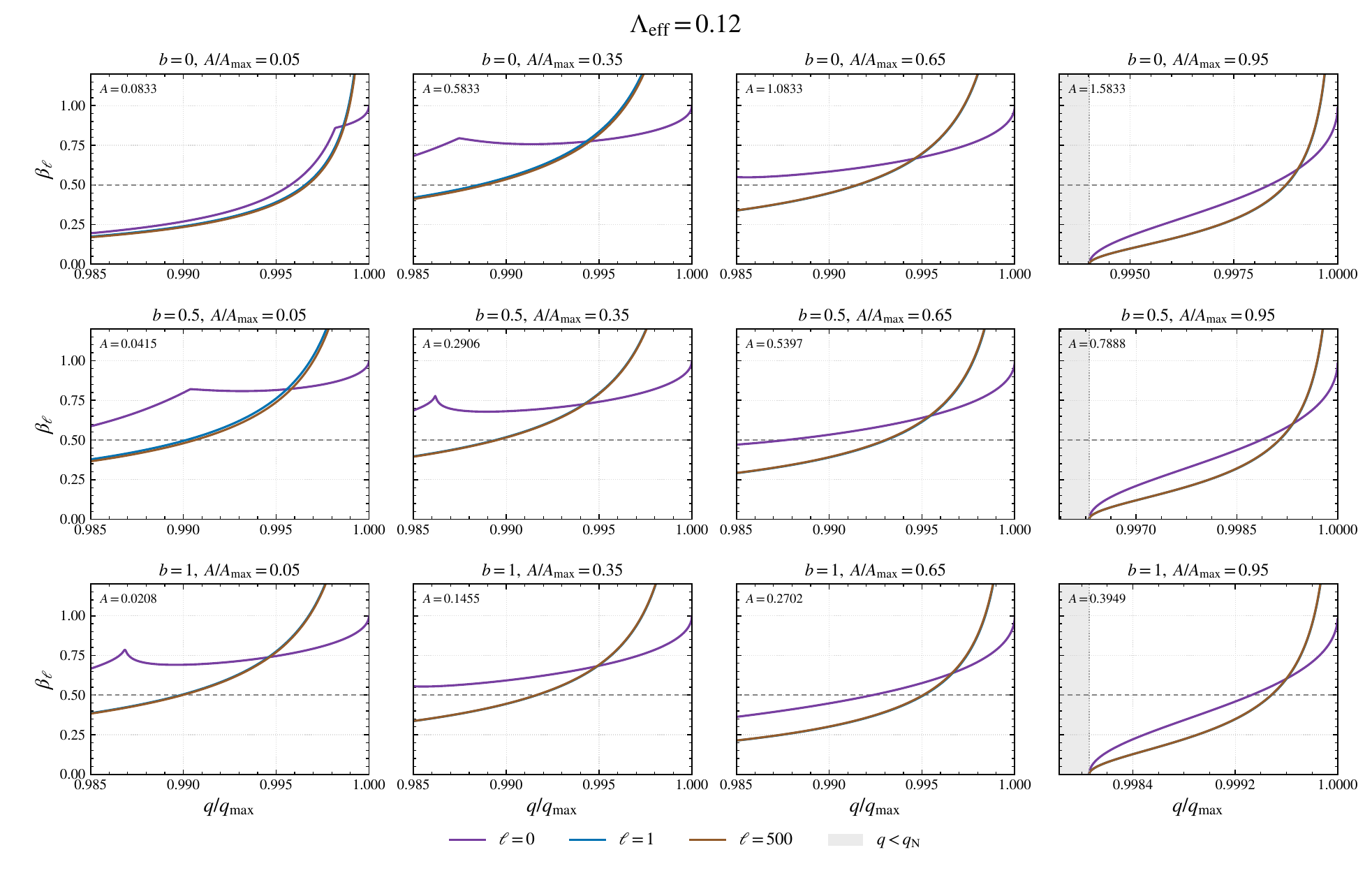}
 \caption{Scalar damping ratios at \(M^2\Lam=0.12\), with the
 same mode labels and scalar threshold as in Fig.~\ref{fig:low}.
 Rows show \(b=0,0.5,1\); columns show
 \(A/A_{\max}(b)=0.05,0.35,0.65,0.95\).
 The DEC holds in the static exterior of every background
 shown, but not always at the Cauchy horizon.
 The shaded left edge, where visible, lies below the Nariai
 lower bound and is outside the three-horizon domain.}
 \label{fig:high}
\end{figure}

Figures~\ref{fig:low}--\ref{fig:high} show how the ordering of
the least-damped \(\ell=0\) and \(\ell=1\) modes and the
large-\(\ell\) PS candidate changes
with intensity. We use the first-order WKB result at
\(\ell=500\) to illustrate the large-\(\ell\) branch. At \(M^2\Lam=0.04\) and \(0.08\), there is no
geometric upper bound on \(A\), and the panels sample four fixed
values of \(A\). In the first three columns the DEC holds everywhere.
At \(0.12\) the columns instead sample fractions of the allowed
\(A_{\max}(b)\), as set by Fig.~\ref{fig:domains}. All backgrounds
plotted at this curvature satisfy the DEC in the static exterior,
but some violate it at the Cauchy horizon.

Moving toward the cold boundary at fixed \(\Lam,A,b\), the
nonzero \(\ell=0\) NE mode eventually has the smallest of the
plotted damping ratios. As the two black-hole horizons coalesce,
the inner-horizon surface gravity tends to zero. The normalized
damping ratio therefore grows for a mode whose decay rate remains
finite and nonzero. The NE damping rate, on the other hand,
decreases along with the surface gravity. In the two insets the
ratio for this mode approaches unity from the subextremal side.
To check this ordering, we compared the two lowest resolved nonzero purely damped
roots at each of \(\ell=0,1,2\) for
\((A,b,M^2\Lam)=(0.1,0.5,0.08)\) and \((0.3,1,0.06)\).
At \(q/q_{\max}=0.999,0.9999,0.99999\),
the least damped of these roots remained at \(\ell=0\).
Its damping approached \(\km\), as in the near-extremal
RN-dS spectrum~\cite{Cardoso2018}. Two-sided integration
confirmed this ordering.

\begin{figure}[!htb]
 \centering
 \includegraphics[width=.85\textwidth]{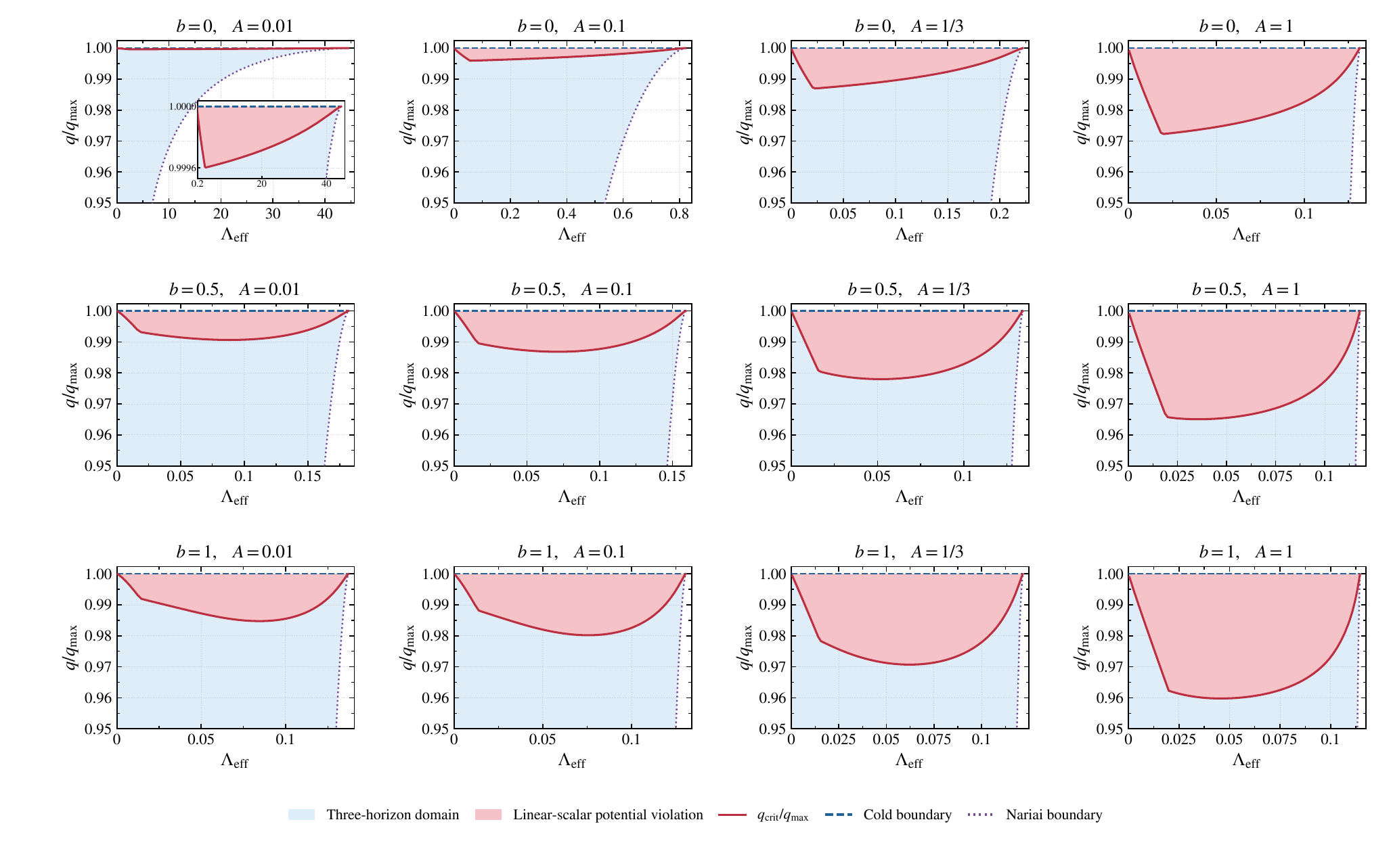}
 \caption{Near-cold intervals of potential SCC violation for the
 linear test scalar (red shading) within the three-horizon domain
 (light blue). Solid red curves give \(q_{\rm crit}/q_{\max}\);
 dashed blue lines mark the cold boundary and dotted purple curves
 the Nariai lower bound where it lies in range. The rows and
 columns use the same \(b\) and \(A\) as Fig.~\ref{fig:low}.
 The inset resolves the narrow interval in the upper-left panel
 at larger \(M^2\Lam\). The plot zooms in on the cold boundary;
 the numerical search also covers lower intensities.}
 \label{fig:threshold}
\end{figure}

At fixed \((M,\Lam,A,b)\), we locate the lower edge of the
near-cold interval by solving
\begin{equation}
 \beta_{\rm cand}(\Lam,A,b,q_{\rm crit})=\tfrac12,
 \qquad q_{\rm N}<q_{\rm crit}<q_{\max}.
 \label{eq:critical}
\end{equation}
The bracket is chosen inside the analytic horizon bounds. The
red band in Fig.~\ref{fig:threshold} extends from the crossing
to the cold boundary, with the degenerate endpoint excluded.
The \(\Lam=0\) limit is likewise outside the de Sitter QNM
calculation.

A change of dominant mode could produce additional crossings.
We sampled the full allowed intensity range at 1,115 combinations
of \(A,b\) and \(M^2\Lam\) along the twelve curves in
Fig.~\ref{fig:threshold}. For each combination we used 35--49
intensities, with finer sampling near the endpoints and on
both sides of the estimated crossing.
At every sampled point below the threshold at least one finite
multipole gave a ratio below \(1/2\). Between the threshold
and the cold limit, we found no further crossing at the sampled
intensities for \(\ell=0,1,2,4,10\) or in the eikonal limit.

We checked the crossing itself with all multipoles through
\(\ell=20\). For the entire \(A=1/3\) column, increasing the
orders to \(74,90\) and the cutoff to \(\ell_{\max}=40\)
shifted \(q_{\rm crit}/q_{\max}\) by less than \(10^{-9}\).
For \(A=b=1\), the shifts were also below \(10^{-9}\) at
representative dS and PS thresholds and at their exchange,
as we varied the radial map and raised the cutoff to \(60\).

\begin{figure}[!htbp]
 \centering
 \includegraphics[width=.85\textwidth]{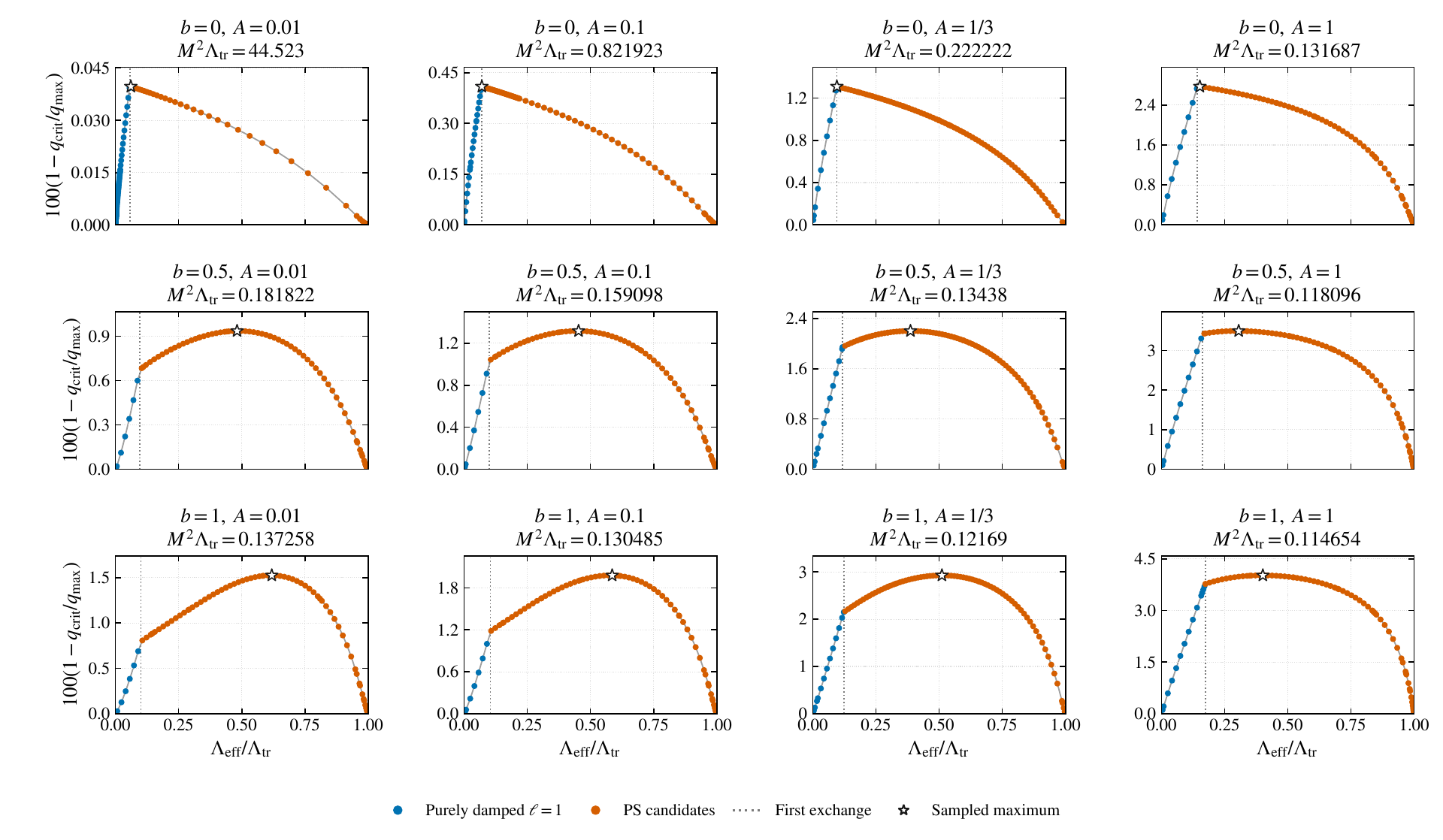}
 \caption{Relative intensity width \(100(1-q_{\rm crit}/q_{\max})\)
 of the intervals in Fig.~\ref{fig:threshold}, in the same row
 and column order. Here \(\Lam/\Lambda_{\rm tr}\) places the
 triple-horizon endpoint of each panel at 1. The value of
 \(M^2\Lambda_{\rm tr}\) is given above each panel, allowing
 conversion back to the scale of Fig.~\ref{fig:threshold}
 (where \(M=1\)). Blue points mark thresholds controlled by the
 purely damped \(\ell=1\) mode and orange points group finite
 oscillatory PS modes with the eikonal PS estimates. Dotted lines mark the first dS--PS exchange;
 stars mark the largest sampled widths in intensity.
 Each panel has its own vertical scale; compare absolute widths
 between panels using Fig.~\ref{fig:threshold}.}
 \label{fig:exchange}
\end{figure}

For \(A=1\), some of the black holes along each critical curve
violate the DEC even at the event horizon. The near-cold interval
is narrow in \(q/q_{\max}\), and its
width varies nonmonotonically with \(\Lam\) for each pair of fluid parameters shown.
At small \(\Lam\) the \(\ell=1\) dS mode controls the
crossing. At intermediate \(\Lam\) a PS candidate sets the
threshold. Figure~\ref{fig:exchange} shows that the transition
from dS to PS control does not generally coincide with the
largest width of the near-cold interval. For \(A=b=1\), the dS mode at \(\ell=1\)
and a PS mode at \(\ell=4\) have equal damping at
\(M^2\Lam\simeq0.01987\). Both give a ratio of \(1/2\)
to numerical accuracy, while the eikonal estimate is \(0.5014\).
The two modes remain distinct: their frequencies in mass
units are \(-0.08130\ii\) and \(0.78653-0.08130\ii\). The interval keeps widening beyond the exchange,
reaching about \(4\%\) of \(q_{\max}\) at \(M^2\Lam\simeq0.046\)
in this example. A separation of the exchange and peak also
occurs in the CDF model \cite{YanCDF2026}.

For other parameter choices the eikonal estimate sets the PS
threshold. For example, at \(A=0.3,\ b=1\) the PS ratios
approach \(1/2\) from above as \(\ell\) increases at the
dS--PS transition. We find nonzero coefficients of the
nonregular solution for the dS mode and the \(\ell=40\) PS
mode there, and for a nonzero \(\ell=0\) NE mode closer to
the cold limit at \(M^2\Lam=0.06\).

At larger \(\Lam\) the angular index of the least damped PS
mode can change. We tracked the oscillatory roots in both
directions along the critical curves using two radial maps.
The changes in the dominant multipole arise from crossings
of the damping rates of different PS modes. The narrowing
of the interval near the right edge of each panel has a
geometric origin. The critical intensity must lie between the
Nariai and cold bounds. Thus the relative intensity width in
Fig.~\ref{fig:exchange} cannot exceed the available fraction
\(1-q_{\rm N}/q_{\max}\) shown in Fig.~\ref{fig:domains}(c),
with both quantities expressed in the same units. As the
triple horizon is approached, the two bounds coincide and
the entire three-horizon interval closes.

\FloatBarrier
\section{Discussion}
\label{sec:discussion}

Along the critical curves discussed in Sec.~\ref{sec:numerics}, the
dominant mode can change while the estimated gap ratio remains at
\(1/2\). We now investigate whether the ratio can cross this
threshold within a single mode family when the two black-hole
horizon radii are held fixed. We first examine how the equation
of state affects scalar decay and blueshift under this constraint.
We then compare the relative separation of the horizons at the
scalar threshold with the corresponding interval in fluid intensity.
In both comparisons we use \(s_h=1-r_-/r_+\), defined in
Eq.~\eqref{eq:gap}.

\subsection{Scalar decay and blueshift at fixed horizon radii}

We compare the black holes in Table~\ref{tab:matched} in three
steps. We first fix the relative horizon separation at a common
\(M^2\Lam\). We then match the two horizon radii individually
in de Sitter units and, finally, the blueshift rate as well.
For each equation of state we tune \(q\) until the inner
and event horizons have the prescribed ratio \(r_-/r_+\).
The monotonicity established in Sec.~\ref{sec:geometry}
makes this choice unique at fixed \(M^2\Lam\). In the first
pair of Table~\ref{tab:matched} we keep \(M^2\Lam=0.04\)
and \(b=1\). Increasing \(A\) from 0 to 0.3 raises
\(r_+\lambda_L/2\) by \(60\%\), but \(r_+\km\) nearly doubles.
The estimated ratio falls from \(0.549\) to \(0.445\), across
the scalar threshold.

\begin{table}[!htbp]
 \centering
 \caption{Scalar decay and blueshift at \(s_h=0.27\). The first two
 rows share \(M^2\Lam\); the last five share \(r_+/L_{\dS}\)
 and hence both black-hole horizon radii in de Sitter units.
 In the last row \(A\) is adjusted to match \(r_+\km\) in
 row five and is rounded for display.
 All backgrounds satisfy the DEC and have \(q_{\rm N}=0\).
 Both rates and the complex frequency are given in event-horizon
 units. The ratio of the two rates gives
 \(\beta_{\rm cand}\) because the eikonal PS term sets the estimate
 in every row. The \(\ell=40\) mode provides a finite-multipole check.}
 \label{tab:matched}
 \footnotesize
 \setlength{\tabcolsep}{2.3pt}
 \begin{tabular}{cccccccccc}
 \toprule
 \(A\)&\(b\)&\(M^2\Lam\)& \(r_+/L_{\dS}\)& \(q/q_{\max}\)&
 \(r_+\lambda_L/2\)& \(r_+\km\)& \(r_+\omega_{40}\)& \(\beta_{40}\)& \(\beta_{\rm cand}\)\\
 \midrule
 0 & 1 & 0.04000 & 0.13648 & 0.99056 & 0.06559 & 0.11952 & \(8.977769-0.065593\ii\) & 0.54878 & 0.54874\\
 0.3 & 1 & 0.04000 & 0.19075 & 0.96873 & 0.10523 & 0.23674 & \(10.804637-0.105240\ii\) & 0.44455 & 0.44452\\
 \midrule
 0 & 1 & 0.03943 & 0.13500 & 0.99061 & 0.06554 & 0.11955 & \(8.984336-0.065549\ii\) & 0.54832 & 0.54828\\
 0.1 & 0.5 & 0.03814 & 0.13500 & 0.98769 & 0.07722 & 0.15581 & \(9.682534-0.077226\ii\) & 0.49564 & 0.49561\\
 0.1 & 1 & 0.03113 & 0.13500 & 0.98531 & 0.08013 & 0.15808 & \(9.898450-0.080138\ii\) & 0.50693 & 0.50688\\
 0.3 & 1 & 0.02320 & 0.13500 & 0.97241 & 0.10458 & 0.23874 & \(11.217320-0.104592\ii\) & 0.43811 & 0.43805\\
 0.106 & 0.5 & 0.03755 & 0.13500 & 0.98737 & 0.07800 & 0.15808 & \(9.730314-0.078005\ii\) & 0.49344 & 0.49340\\
 \bottomrule
 \end{tabular}
\end{table}

The first two rows also show that fixing \(s_h\) at a common
\(M^2\Lam\) leaves a substantial difference in \(r_+/L_{\dS}\).
For the last five rows we therefore adjust both \(M^2\Lam\)
and the intensity to keep \(r_+/L_{\dS}=0.135\) and \(s_h=0.27\)
fixed. This fixes \(r_-/L_{\dS}\) as well, while allowing the
mass in de Sitter units and the exterior geometry to change.
Comparing rows three and six, we find that increasing \(A\)
from 0 to 0.3 at \(b=1\) still takes the estimated ratio from
above to below \(1/2\).

The blueshift can change at fixed horizon radii because the
radial Einstein equation constrains a weighted integral of the
density between the horizons, whereas the surface gravity
depends on the density at the Cauchy horizon itself.
To see this, measure lengths in units of the event-horizon
radius and write
\begin{equation}
 x=\frac{r}{r_+},\quad y=\frac{r_-}{r_+},\quad
 R(x)=r_+^2\rho(r_+x),\quad R_\infty=r_+^2\Lam .
\end{equation}
Matching the two radii in de Sitter units fixes \(y\) and
\(R_\infty=3(r_+/L_{\dS})^2\). Integrating
Eq.~\eqref{eq:einstein} between the two zeros of \(rf\)
and evaluating it at the inner horizon gives
\begin{equation}
 \int_y^1 x^2 R(x)\,\dd x=1-y,\qquad
 r_+\km=\frac{y^2R(y)-1}{2y}.
 \label{eq:matched}
\end{equation}

At fixed horizon radii in de Sitter units, increasing either
\(A\) or \(b\) alone strictly increases \(r_+\km\).
To see this, compare two subextremal solutions that differ
in one of these parameters, taking the larger value in the
second solution. At a common density \(R>R_\infty\), the logarithmic
slope in Eq.~\eqref{eq:slope} is larger for the second
profile, since \(0<R_\infty/R<1\). The profiles therefore
cannot coincide throughout the interval. Their equal integrals
in Eq.~\eqref{eq:matched} require at least one crossing in
\((y,1)\). At a crossing \(x_*\) with density \(R_*\),
\begin{equation}
 (R_2-R_1)'(x_*)
 =-\frac{R_*}{x_*}
 \left[\gamma_{\rho,2}(x_*)-\gamma_{\rho,1}(x_*)\right]<0 .
 \label{eq:crossing}
\end{equation}
Here the prime denotes differentiation with respect to \(x\).
Every crossing is thus from above to below as \(x\) increases,
so there can be only one. The second profile has higher density
at the Cauchy horizon and lower density at the event horizon.
By Eq.~\eqref{eq:matched}, \(r_+\km\) increases strictly.
Since \(r_+/L_{\dS}\) is fixed, the same ordering holds for
\(L_{\dS}\km\).

The PS decay rate probes the density farther out. Using
Eq.~\eqref{eq:einstein} and its radial derivative, we can
write Eq.~\eqref{eq:lyapunov} as
\begin{equation}
 \lambda_L^2=\Omega_{\rm ph}^2
 \left[1-\tfrac12 r_{\rm ph}^2\rho(r_{\rm ph})
                       \gamma_\rho(r_{\rm ph})\right],
 \label{eq:ph-density}
\end{equation}
where \(\Omega_{\rm ph}=\sqrt{f(r_{\rm ph})}/r_{\rm ph}\)
is the angular frequency of the circular null orbit.
The density and its slope at this orbit need not respond
to the equation of state in the same way as the density
at \(r_-\). In particular, where \(\rho\gg\Lam\), the slope
approaches \(3(1+A)\), independently of \(b\). At intermediate
densities, the factor \((\Lam/\rho)^{1+b}\) in
Eq.~\eqref{eq:slope} can still be sensitive to \(b\).

Rows four to six of Table~\ref{tab:matched} illustrate how
these different radial dependences affect the scalar diagnostic.
At \(A=0.1\), increasing \(b\) from 0.5 to 1 leaves the density
at the Cauchy horizon close to \(42\Lam\), while the density
at the photon orbit falls from \(2.66\Lam\) to \(2.37\Lam\).
In event-horizon units the PS decay rate increases by \(3.8\%\)
and the blueshift rate by only \(1.5\%\). The estimated gap
ratio thus rises from \(0.496\) to \(0.507\). Increasing \(A\)
from 0.1 to 0.3 at \(b=1\) instead raises the blueshift rate by
\(51\%\) and the PS decay rate by \(31\%\), bringing the ratio
down to \(0.438\).

We traced both changes by matching the two horizon radii
at each intermediate step. The PS family sets the estimated
gap at every point sampled along both paths, and all the
backgrounds satisfy the DEC. The PS damping ratios at
\(\ell=20,40,60\) cross \(1/2\) in the same direction as
the eikonal estimate on each path. The crossing positions
approach the eikonal values as \(\ell\) increases.
The opposite shifts in the scalar diagnostic thus arise
from the different relative changes in decay and blueshift,
without a change of the dominant mode family.

To isolate the effect of exterior decay, we next match the
blueshift rate as well as the two black-hole horizon radii.
At fixed \(y\) and \(r_+/L_{\dS}\), matching \(R(y)\)
fixes both \(r_+\km\) and \(L_{\dS}\km\) by Eq.~\eqref{eq:matched}.
Eliminating \(q\) from Eq.~\eqref{eq:density} in favor of \(R(y)\)
gives
\begin{equation}
 R(x)^{1+b}=R_\infty^{1+b}
 +\bigl[R(y)^{1+b}-R_\infty^{1+b}\bigr]
 \left(\frac{y}{x}\right)^{3(1+A)(1+b)}.
 \label{eq:compensation}
\end{equation}
For fixed \(b\) the right-hand side decreases strictly with
\(A\) at every \(x>y\), so the integral constraint in
Eq.~\eqref{eq:matched} admits at most one \(A\).
Starting from row five of Table~\ref{tab:matched}, we find a
solution in \(0.1\le A\le0.11\) for each \(b\) sampled between
1 and 0.5. At \(b=0.5\) this gives \(A\simeq0.105845\)
(row seven). The mass and the cosmological horizon are free
to change: \(r_c/L_{\dS}\) decreases from \(0.876\) to \(0.863\).

With \(r_+\km\) unchanged, the PS decay rate in event-horizon
units falls by \(2.7\%\). Both the orbital frequency and the
square-root factor in Eq.~\eqref{eq:ph-density} decrease.
The estimated gap ratio falls from \(0.507\) to \(0.493\).
The difference is already apparent at \(\ell=3\): two-sided
integration gives PS damping ratios of \(0.514\) and \(0.498\)
for rows five and seven, respectively. At both endpoints the
\(\ell=3\) and \(40\) PS modes have nonzero coefficients of the
nonregular solution at the Cauchy horizon.
At 41 points along this sequence we computed the spectrum through
\(\ell=60\). The PS modes at \(\ell=20,40,60\) cross \(1/2\)
in the same direction. Repeating the matching at \(s_h=0.269\) and
\(0.271\) also places the two endpoints on opposite sides of
the threshold.

\subsection{Horizon separation at the SCC threshold}

The narrow intervals in Fig.~\ref{fig:exchange} show how closely
\(q\) must be tuned to its cold value. We now compare this tuning with the
actual separation of the horizons at the threshold. Consider first how
\(q\) enters the density at fixed \(\Lam\). For positive fluid intensity,
Eq.~\eqref{eq:density} gives the two power laws
\begin{equation}
 \begin{aligned}
 \rho(r)&\propto r^{-3(1+A)} && (r\to0),\\
 \rho(r)-\Lam&\propto r^{-3(1+A)(1+b)} && (r\to\infty).
 \end{aligned}
 \label{eq:falloff}
\end{equation}
Increasing \(A\) steepens both the central density profile and
the falloff of the excess density at large radius. Varying \(b\)
changes the outer falloff and the transition between the two
regimes while leaving the central exponent unchanged.

The dimensions of \(q\) depend on \(A\). Even after normalizing
by the cold value, the width depends on whether we measure
the source by \(q\) or by the central density coefficient \(D\).
Since \(D\) is proportional to \(q^{1+A}\) at fixed equation
of state, Eq.~\eqref{eq:central} gives
\begin{equation}
 1-\frac{D_{\rm crit}}{D_{\max}}
 =1-\left(\frac{q_{\rm crit}}{q_{\max}}\right)^{1+A}.
 \label{eq:widths}
\end{equation}
Here the subscripts refer to the threshold and the cold limit.
At fixed \(A\) and \(b\), the two widths are maximized at the
same value of \(M^2\Lam\). Their dependence on \(A\), however,
can be qualitatively different.

\begin{figure}[!hbt]
 \centering
 \includegraphics[width=.89\textwidth]{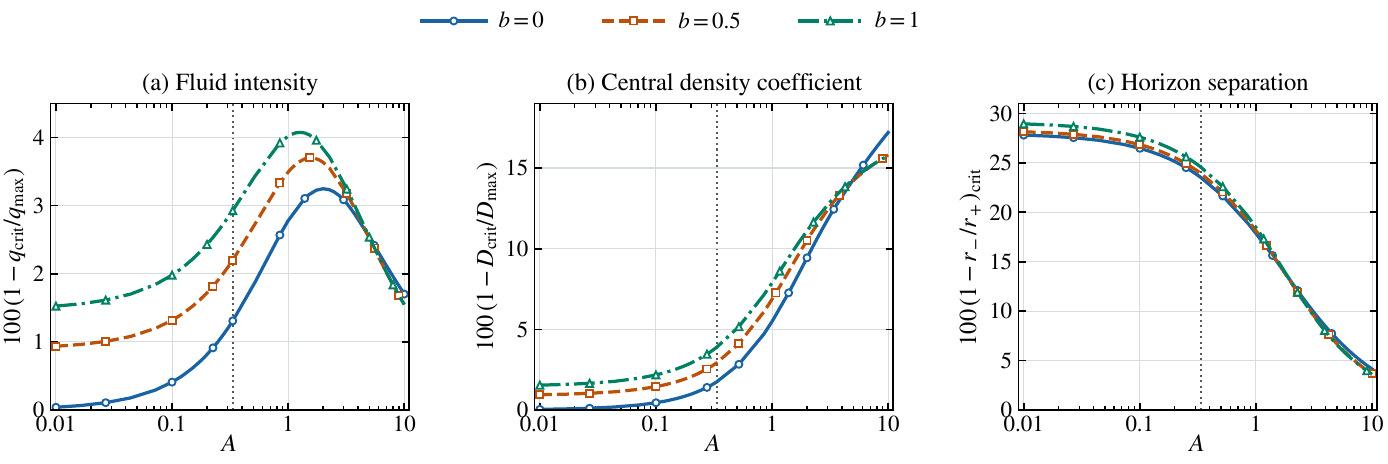}
 \caption{Largest sampled extent of the near-cold interval as a function of \(A\),
 expressed as a percentage of (a) the cold intensity, (b) the cold value
 of the central density coefficient \(D\), and (c) the event-horizon radius
 at the threshold. At each of 56 values of \(A\) per curve we vary
 \(M^2\Lam\) at fixed \(b\). Panels (a) and (b) share a maximizing
 background; panel (c) uses a separate search. Symbols distinguish the
 curves and are shown at selected points. The dotted vertical lines mark \(A=1/3\), the largest value for which the DEC holds at all radii.}
 \label{fig:eos-peak}
\end{figure}

A geometric measure is the relative horizon separation of
Eq.~\eqref{eq:gap}, \(s_{h,\rm crit}=s_h(q_{\rm crit})\). By monotonicity, all intensities between the threshold and the
cold boundary give smaller separations. Near an ordinary cold double root the leading
terms in the lapse are quadratic in \(r-r_d\) and linear in
\(q-q_{\max}\). Solving for the two roots yields
\begin{equation}
 \begin{aligned}
 s_{h,\rm crit}
 &=\frac{2}{r_d}\sqrt{\frac{2q_{\max}\,\partial_q f(r_d,q_{\max})}
 {f''(r_d,q_{\max})}}
 \sqrt{1-\frac{q_{\rm crit}}{q_{\max}}}\\
 &\quad+O\!\left(1-\frac{q_{\rm crit}}{q_{\max}}\right).
 \end{aligned}
 \label{eq:splitting}
\end{equation}
The coefficient depends on the fluid parameters and on
\(\Lam\). The expansion is not uniform near the triple horizon,
where \(f''(r_d)\) vanishes. We therefore use the numerical
horizon radii throughout Fig.~\ref{fig:eos-peak}.

Figure~\ref{fig:eos-peak} compares the three measures.
For each \(A,b\) we vary \(M^2\Lam\), refining the search
for the largest intensity width and the largest horizon
separation independently. We check the selected thresholds
through \(\ell=40\). For all three values of \(b\), as \(A\)
increases up to \(1/3\), both source widths grow while the
largest horizon separation decreases. Beyond \(1/3\) only
the width in \(q\) turns over. The largest fractional change
in \(D\) continues to increase and the largest separation
continues to decrease.

At \(A=0.01,\ b=0\), a change of only
\(0.040\%\) in intensity from the cold limit corresponds to
a separation of about \(28\%\) of the event-horizon radius.
Moreover, at \(A=1/3,\ b=1\), the largest sampled horizon
separation occurs at a lower \(M^2\Lam\) than the widest
interval in intensity. The maximum in Fig.~\ref{fig:eos-peak}\,(a)
thus characterizes how closely the fluid intensity must be
tuned to its cold value, rather than how close the two horizons
are at the scalar threshold.

\FloatBarrier
\section{Conclusions}
\label{sec:conclusions}

Two MCDF black holes with the same Cauchy and event horizon
radii and the same inner-horizon blueshift rate in de Sitter
units can have estimated scalar gap ratios on opposite sides
of \(1/2\). The two horizon conditions fix a weighted integral
of the density between the horizons, whereas the blueshift
depends on the density at the inner horizon itself. At fixed
radii, increasing either \(A\) or \(b\) separately steepens
the radial profile at any common density above its asymptotic
value. The integral constraint then forces the two profiles
to cross exactly once between the horizons. The density at
the Cauchy horizon increases, and so does the blueshift.

The PS decay rate probes the geometry farther out, near the
unstable circular null orbit. Along the two single-parameter sequences of
matched black holes studied here, it grows faster than the
blueshift when \(b\) increases and more slowly when \(A\)
increases. The estimated gap ratio crosses \(1/2\) upwards in
the first comparison and downwards in the second. Both crossings
occur within the PS family on backgrounds satisfying the
dominant energy condition.

The range of intensities available for such comparisons is
bounded above by the cold branch and, at sufficiently large
asymptotic curvature, below by the Nariai branch. Our analytic
parametrization describes both branches up to their junction
at a triple horizon.
As \(\Lam\to0^+\) at fixed mass, the cold merger radius \(r_d\)
and the corresponding intensity \(q_{\max}\) approach finite,
nonzero limits for \(A>0\). In the CDF case (\(A=0,\ b=1\)),
both \(r_d\) and \(q_{\max}\) tend to zero in this limit.
At each sampled positive curvature along the critical curves,
our search resolved a single interval with
\(\beta_{\rm cand}>1/2\) extending towards the cold limit.
Along the threshold, dS modes give way to PS modes as the
asymptotic curvature increases. At fixed curvature, the nonzero
\(\ell=0\) NE mode can instead become the least damped mode
after the threshold has been crossed.

A narrow interval in fluid intensity need not correspond to a
small horizon separation. Across the part of our grid satisfying
the DEC at all radii, the largest sampled fractional width in
intensity grows with \(A\), while the largest relative horizon
separation at the threshold shrinks.
The interpretation in terms
of SCC assumes that generic initial data excite the least damped
radiative modes and that these modes contribute to the nonregular
part of the scalar field at the Cauchy horizon.
Under these assumptions, differences in photon-sphere trapping
can change the outcome of the linear scalar SCC test even when
the Cauchy and event horizon radii and the blueshift rate are
held fixed.

\acknowledgments
This work was supported by the National Natural Science Foundation
of China under Grant No.~12305070 and the Basic Research Program of
Shanxi Province under Grant Nos.~202303021222018 and 202303021221033.
The authors used ChatGPT and Codex (OpenAI) to assist with analytical
derivations, numerical implementation, and manuscript preparation.
All results were independently verified by the authors, who take full
responsibility for this work.

\bibliographystyle{JHEP}
\AddToHook{cmd/thebibliography/after}{\setlength{\itemsep}{3.3pt plus .3pt minus .2pt}}

\bibliography{references,cdf_context}
\end{document}